\documentclass[letterpaper, 10 pt, conference]{ieeeconf}  

\IEEEoverridecommandlockouts                              

\usepackage{amsmath} 
\usepackage{graphicx}
\usepackage{subfigure}
\usepackage{siunitx}
\usepackage{overpic}
\usepackage{rotating}
\usepackage{tabularx}
\usepackage{underscore}
\usepackage{hyperref}
\hypersetup{hidelinks,
	colorlinks=true,
	allcolors=black,
	pdfstartview=Fit,
	breaklinks=true}
\usepackage{cite}
\usepackage{amssymb}  
\usepackage{xcolor}
\usepackage{algorithm}
\usepackage{algpseudocode}

\renewcommand{\dblfloatsep}{0pt} 
\renewcommand{\dbltextfloatsep}{0pt} 
\renewcommand{\intextsep}{0pt} 

\allowdisplaybreaks 

\def\aujour{\number\day \space \ifcase\month\or
janvier\or f�vrier\or mars\or avril\or mai\or
juin\or juillet\or ao�t\or septembre\or octobre\or
novembre\or d�cembre\fi \space \number\year}

\def\cH{{\cal H}}

\def\cL{{\cal L}}

\newtheorem{remark}{Remark}
\newtheorem{ass}{Assumption}
\newtheorem{lemma}{Lemma}

\newtheorem{theorem}{Theorem}
\newtheorem{defi}{Definition}

\def\C{{\setbox0=\hbox{$\displaystyle{\rm C}$}
        \hbox{\hbox to0pt{\kern 0.4\wd0\vrule height 0.95\ht0\hss}\box0}}}
\def\Q{{\setbox0=\hbox{$\displaystyle{\rm Q}$}%
    \hbox{\raise 0.2\ht0\hbox to0pt{\kern 0.4\wd0\vrule height
    0.85\ht0\hss}\box0}}} 

\def\cH2{{\cal H}_2} 

\def\cL2{\mathop{\mathcal L}_{2}} 

\def\cRH2{\mathop{\cal R \cal H}_2} 
\def\cRL2{\mathop{\cal R \cal L}_{2}} 

\DeclareMathOperator*{\diag}{diag}

\makeatletter
\DeclareRobustCommand\sfrac[1]{\@ifnextchar/{\@sfrac{#1}}
                                            {\@sfrac{#1}/}}
\def\@sfrac#1/#2{\leavevmode\kern.1em\raise.5ex
         \hbox{$\m@th\fontsize\sf@size\z@
                           \selectfont#1$}\kern-.1em
         /\kern-.15em\lower.25ex
          \hbox{$\m@th\fontsize\sf@size\z@
                            \selectfont#2$}}
\makeatother

\newcommand{\Pt}[1]{\big(Q_{#1}+(N-1)I_{n_{#1}}\big)}
\newcommand{\at}[1]{\big(\lambda_{\max}(Q_{#1})+N-1\big)}
\newcommand{\PtHat}[1]{\big(\hat{Q}_{#1}+(N-1)I_{n_{#1}}\big)}
\newcommand{\atHat}[1]{\big(\lambda_{\max}(\hat{Q}_{#1})+N-1\big)}

\newcommand{\He}{\operatorname{He}}

\title{\LARGE \bf
Distributed learning-based contraction observer\\ for interconnected autonomous nonlinear systems}

\author{Yasmine Marani\textsuperscript{1}, Karl Henrik Johansson\textsuperscript{1}
\thanks{\textsuperscript{1}Department of Decision and Control Systems, KTH Royal Institute of Technology, SE-100 44, Stockholm, Sweden.
{\tt\footnotesize ymarani@kth.se,
kallej@kth.se. } The authors are also affiliated with Digital Futures.} %
}

\begin{document}

\newcommand{\ML}[1]{\textcolor{red}{ #1}}
\maketitle
\thispagestyle{empty}
\pagestyle{empty}

\begin{abstract}
The challenges of nonlinear observer design carry over to the distributed setting, with additional layers of complexity. In both multi-agent systems and systems with distributed sensing, recovering the entire state of the system from local measurements is often infeasible due to lack of observability. In the present paper, we propose a novel distributed observer for interconnected nonlinear systems, in which each local observer combines a nonlinear correction term, driven by its local measurements, with a linear coupling term combining information exchanged from neighboring nodes. The correction terms are designed using a contraction condition at each node, which requires only local data, together with a small-gain-type condition on the interconnections. We show that, under these conditions, the observer achieves exponential omniscience, i.e., every node reconstructs the entire state at an exponential rate, provided that the coupling gain exceeds an explicit threshold. A physics-informed neural network (PINN) is used to learn the observers’ correction terms and the associated contraction metrics. Numerical examples on a power grid and a network of Genesio–Tesi chaotic systems illustrate the effectiveness of the proposed observer, including a comparison with a distributed high-gain observer.
\end{abstract}

\section{Introduction}
The problem of distributed state estimation has received increasing attention in recent years, motivated by numerous applications \cite{Olfati2004}. Examples include distributed sensors where each sensor has only partial measurements of the state of the plant, and multi-agent systems where each agent is interested in estimating its own local states together with the states of other agents. In such scenarios, estimating the full states using only the local sensor measurements is often infeasible due to lack of observability. To overcome this issue, a network of observers can be designed by combining local measurements with information exchange from neighboring nodes in order to achieve global asymptotic estimation of the system's states. Such a convergence property is referred to as \textit{asymptotic omniscience} \cite{park2017design}, which formalizes the concept of consensus in the context of distributed state estimation. 

Distributed state estimation has been extensively explored for linear systems. 
Distributed Kalman filters were proposed in \cite{ olfatisaber2007distributed, khan2008distributing,carli2008communication}. Variations of distributed Luenberger-like observers were proposed in \cite{kim2016distributed, park2017design, mitra2018distributed, wang2018distributed, Han2019}. The work in \cite{Han2019} proposed a simple and mathematically elegant design approach based on the Kalman observability decomposition, with observer gains computed using linear matrix inequalities (LMIs). Inspired by  \cite{Han2019}, a number of foundational results on distributed nonlinear observers were reported in \cite{BATTILOTTI2019}, providing semi-global omniscience for nonlinear systems with bounded state trajectories and nonlinearities satisfying incremental homogeneity properties. Later on, a distributed high-gain observer for triangular nonlinear systems was proposed in \cite{Wu2022} using an analogous observability decomposition design as in \cite{Han2019}. Various distributed high-gain observers followed in \cite{xu2023bdistributed, Zemouch2025}. However, many of the aforementioned distributed observers are designed for specific classes of nonlinear systems, in which the whole network is assumed to have a triangular structure. This restricts the interactions between the nodes, and hence the physical networks that can be considered. Moreover, their design often requires network-wide knowledge of the observer parameters. To address these challenges, this work proposes a distributed contraction observer for interconnected nonlinear systems, without requiring any particular structure of the system nonlinearities or the interactions between the nodes. The implementation is fully decentralized, as each node only uses its own measurements and information received from its neighbors. The design of each local observer's correction term relies solely on local information; only the choice of the coupling gain requires network-level information, limited to a few scalar quantities per node, such as the local contraction rates and the spectrum of contraction matrices. \\
\noindent
Contraction theory traces its origin back to S. Banach \cite{Banach1922} for the fixed-point problem. It was later formulated for the analysis of nonlinear systems in \cite{Demidovic1961, Krasovskii1963,boyd1994linear, LOHMILLER1998683}. Contraction theory focuses on establishing the convergence of any two trajectories of a nonlinear system to each other irrespective of the knowledge of a nominal trajectory or equilibrium point. Loosely speaking, a nonlinear system is said to be contracting if it forgets its initial condition and its trajectories converge to each other exponentially, which are appealing attributes for the purpose of observer design. Specifically, contraction theory offers a simple and general approach for designing observers for a general class of smooth nonlinear systems achieving global exponential convergence. While a number of nonlinear contraction-based controllers and observers have been proposed in the literature \cite{slotine1996a, slotine1996b, lohmiller1997, LOHMILLER1998683, sanfelice2011convergence, dani2014observer, manchester2018contracting}, their practical implementation has been hindered by the challenge of solving the matrix partial differential inequality (MPDI) involved in the design. Recent works \cite{sun2021b, giaccagli2024, MaraniIsrael2025, maraniisrael2026integrating} rely on machine learning techniques to design contraction-based controllers and observers by incorporating the MPDI in the training process. While a distributed contraction-based controller was proposed in \cite{shiromoto2016, shiromoto2019}, and a synchronization approach based on contraction for homogeneous systems was proposed in \cite{giaccagli2024}, to the best of our knowledge, a distributed observer based on contraction theory has not yet been explored. Furthermore, although the control laws in \cite{shiromoto2016, shiromoto2019} are implemented in a distributed fashion, their design requires solving the MPDI centrally. 

The main contribution of this paper is a distributed learning-based contraction observer achieving exponential omniscience for a general autonomous nonlinear system, where the design of the local observer's correction terms is based only on local information. The proposed distributed learning-based observer consists of a copy of the system augmented with a nonlinear correction acting as output injection, a coupling matrix, and a scalar coupling gain to achieve consensus between the estimates of all local observers.  An MPDI is derived to design the correction term and the contraction metric at each node independently of the others. Subsequently, conditions are derived on the local contraction rates and contraction metrics to achieve exponential omniscience by appropriately designing the coupling gain. A physics-informed neural network (PINN) is used to learn the observer's correction term for each node by incorporating the MPDI and the required conditions for the observer's convergence in the learning process. 

The rest of the paper is organized as follows: Section \ref{sec:prelim} introduces notation and background on graph theory, and states the problem treated in this work. The proposed distributed contraction observer is introduced in Section \ref{sec:mainresult} along with the main theorem that guarantees its convergence. A physics-informed loss is introduced in Section \ref{sec:learning} to learn the observer's gain and contraction metric. The performance of the proposed observer is illustrated through two numerical examples in Section \ref{sec:sim}, and compared with a distributed high-gain observer (DHG). The paper is concluded by Section \ref{sec:conclusion}, providing a summary of the contributions and future work directions.

\section{Preliminaries and Problem Formulation}
\label{sec:prelim}
\subsection{Preliminaries}
\subsubsection{Notation}
Let $\mathbb{R}$ denote the set of real numbers and $\mathbb{R}^{n\times m}$ the set
of real $n\times m$ matrices. For $x\in\mathbb{R}^n$, $\|x\|:=\sqrt{x^\top x}$, and for
$A\in\mathbb{R}^{n\times m}$, $\|A\|:=\sup_{\|x\|=1}\|Ax\|$ is the induced $2$-norm.
The identity matrix is $I$, and $\mathbf{1}_N\in\mathbb{R}^N$ is the vector of all ones. Let $\mathbb{S}^n:=\{P\in\mathbb{R}^{n\times n}: P=P^\top\}$ and
$\mathbb{S}^n_+:=\{P\in\mathbb{S}^n: x^\top Px>0,\ \forall x\neq 0\}$. For $P\in\mathbb{S}^n_+$,
$\lambda_{\min}(P)$ and $\lambda_{\max}(P)$ denote, respectively, its smallest and largest eigenvalues. For $A,B\in\mathbb{S}^n$, $A\preceq B$ ($A\prec B$) means that
$B-A$ is positive semidefinite (definite). For a square matrix $A$,
$\mathrm{He}\{A\}=\frac{1}{2}(A+A^\top)$. 
Given $a_1,\dots,a_N \in\mathbb{R}$, $\mathrm{diag}(a_1,\dots,a_N)$ is a diagonal matrix with entries $a_i$;
for matrices $A_i$, $\mathrm{blkdiag}(A_1,\dots,A_N)$ is a block-diagonal matrix with diagonal
blocks $A_i$, and $\mathrm{col}\{v_1,\dots,v_N\}:=[v_1^\top,\dots,v_N^\top]^\top$ .
The Kronecker product is denoted by $\otimes$. The class of continuously differentiable functions is denoted by $\mathcal{C}^1$. For $\varsigma>0$, $\mathrm{softplus}_\varsigma(s):=\tfrac{1}{\varsigma}\ln\!\big(1+e^{\varsigma s}\big)$. Finally, we denote by $[.]_+ =\max\{0, .\}.$

\subsubsection{Graph theory}
A weighted directed graph is denoted  $\mathcal{G} = (\mathcal{V}, \mathcal{E}, \mathcal{A})$,
where $\mathcal{V} = \{1, 2, \ldots, N\}$ is a finite nonempty set of nodes,
$\mathcal{E} \subset \mathcal{V} \times \mathcal{V}$ an edge set of ordered pairs of nodes, and
$\mathcal{A} = [a_{ij}] \in \mathbb{R}^{N \times N}$ denotes the adjacency matrix. Its $(i, j) $ entry
$a_{ij}$ is the weight associated with the edge $(i,j)$. We have $a_{ij} \neq 0$ if and only if
$(i,j) \in \mathcal{E}$. Otherwise $a_{ij} = 0$. An edge $(i,j) \in \mathcal{E}$ designates that the
information flows from node $i$ to node $j$. A graph is undirected if it has the property
that $(i,j) \in \mathcal{E}$ implies $(j, i) \in \mathcal{E}$ for all $i, j \in \mathcal{V}$.  A directed
path from node $i_1$ to $i_l$ is a sequence of edges $(i_k, i_{k+1})$, $k = 1, 2, \ldots, l-1$ in the
graph. A directed graph $\mathcal{G}$ is strongly connected if between any pair of distinct nodes $i$
and $j$ in $\mathcal{G}$, there exists a directed path from $i$ to $j$,  $\forall i, j \in \mathcal{V}$.\\
The Laplacian $\mathcal{L} = [l_{ij}] \in \mathbb{R}^{N \times N}$ associated to the graph $\mathcal{G}$ is defined as
$\mathcal{L} := \mathcal{D} - \mathcal{A}$, where $\mathcal{D}$ is a diagonal matrix whose $i$th diagonal entry 
is  $d_i = \sum_{j=1}^{N} a_{ij}$. By construction, $\mathcal{L}$ has a zero
eigenvalue with a corresponding eigenvector $\mathbf{1}_N$. Furthermore, if $\mathcal{G}$ is strongly connected, all the other eigenvalues have strictly positive real parts. The lemma below will be useful in establishing the main result.
\begin{lemma}[{[\citen{Olfati2004}]}]
Assume $\mathcal{G}$ is a strongly connected digraph. Then there exists a unique strictly positive row vector $r=\begin{bmatrix}
    r_1,& \dots, & r_N 
\end{bmatrix}$    
such that $r\mathcal{L}=0$ and $r\mathbf{1}_N=N$. Define $\mathcal{R}:=\mathrm{diag}(r_1, \dots, r_N)$, then $\hat{\mathcal L}=\mathcal R\mathcal L+\mathcal L^\top\mathcal R\succeq0$ has a simple zero
eigenvalue, and there is an orthogonal matrix $U=\big[\tfrac1{\sqrt N}\mathbf 1_N\ \ U_2\big]$ with
$U^\top\hat{\mathcal L}U=\diag\{0,\Lambda_2\}$, $\Lambda_2=\diag\{\lambda_2,\dots,\lambda_N\}$, with $0<\lambda_2\le \dots \leq \lambda_N$.
\label{lemL}
\end{lemma}
\subsection{Problem statement}
Consider the following interconnected nonlinear autonomous system over a strongly connected communication graph $ \mathcal{G}$:
\begin{align}
\dot x_i &= f_i(x_i, x_{-i}), \notag \\
     y_i &= h_i(x_i); \hspace{0.5cm}  \qquad i\in \mathcal{V}=\{1,\hdots,N\},
\label{system}
\end{align}
where $x_i \in \mathcal{X}_i\subseteq\mathbb{R}^{n_i}$ is the state of node $i$, $x_{-i} \in \mathcal{X}_{-i} \subseteq\mathbb{R}^{n-n_i}$ is the concatenation of the states of all other nodes $j\in\mathcal{V}\setminus\{i\}$, with $n=\sum_{i=1}^{N}n_i$, and $y_i\in\mathcal{Y}_i\subseteq \mathbb{R}^{p_i}$ is the output. The set $\mathcal{X}_i$ is assumed to be convex for all $i\in \mathcal{V}$.  The vector fields $f_i$ and $h_i$ are assumed to be continuously differentiable on $\mathcal{X}_i\times\mathcal{X}_{-i}$ and $\mathcal{X}_i$, respectively. Define the collective state of the system \eqref{system} by $x=\mathrm{col}\{x_1,\dots,x_N\} \in \mathcal{X} \subseteq \mathbb{R}^n$, with collective dynamics described by $f(x)=\mathrm{col}\{f_1(x_1, x_{-1}),\dots,f_N(x_N, x_{-N})\}$. The overall interconnected system can be written in the form
\begin{align}
\dot x &= f(x), \notag \\
     y_i &= h_i(x_i); \hspace{0.5cm}  \qquad i\in\{1,\hdots,N\}.
\label{allsystem}
\end{align}
The objective of the present paper is to construct an observer for the interconnected nonlinear system \eqref{allsystem} at each node $i\in \mathcal{V}$, to locally estimate $x_i$ and $x_{-i}$ based on its own local measurements and information exchange from its neighbors.
While it is unlikely that the pair $(f(x), h_i(x))$ is differentially detectable, we assume that the system is jointly differentially detectable, i.e., the pair $(f(x), h(x))$ is differentially detectable, with $h(x)=\mathrm{col}\{h_1(x_1),\dots, h_N (x_N)\}$. The reader is referred to \cite{BERNARD2022} for the definition of differential detectability.  Local measurements are fused with exchanged information from neighboring nodes to estimate the collective state $x$ at each node. Such an observer is called a distributed observer.

We assume that system \eqref{system} satisfies the following Lipschitz assumption.
\begin{ass}\label{ass:lip}
There exist constants $\ell_{ij}\ge 0$, $i,j\in\mathcal{V}$, such that for all
$i\in\mathcal{V}$ and all $x,\hat{x}\in\mathcal{X}$,
\begin{align*}
  \|f_i(x_i,x_{-i})-f_i(x_i,\hat{x}_{-i})\| &\le \textstyle\sum_{j\ne i}\ell_{ij}\,\|x_j-\hat{x}_j\|,\\
  \|f_i(x_i,x_{-i})-f_i(\hat{x}_i,x_{-i})\| &\le \ell_{ii}\,\|x_i-\hat{x}_i\|.
\end{align*}

\end{ass}
\noindent
This assumption is often satisfied, at least locally, to guarantee the uniqueness of the solution of the dynamical system.

\section{Main result}
\label{sec:mainresult}
The proposed distributed observer consists of $N$ local observers; one at each node $i$ to estimate $x_i$ and $x_{-i}$, and has the following structure:
\begin{equation}
  \dot z^i=f(z^i)+E_i\,k_i\big(z^i_i,y_i\big)+\gamma \Phi_i\sum_{j=1}^N a_{ij}\,(z^j-z^i),
  \label{obsi}
\end{equation}
where $z^i=\mathrm{col}\{z^i_1,\hdots, z^i_N\}\in \mathbb{R}^n$, with
$z^i_j \in \mathbb{R}^{n_j}$, $a_{ij}$ are the entries of the
adjacency matrix of the strongly connected digraph $\mathcal{G}$, and the matrix $E_i\in\mathbb{R}^{n\times n_i}$ is given by
$$E_i=\mathrm{col}\big\{0_{n_1\times n_i},\dots,I_{n_i},\dots,0_{n_N\times n_i}\big\}.$$

The nonlinear correction term $k_i:\mathbb{R}^{n_i}\times\mathbb{R}^{p_i}\rightarrow \mathbb{R}^{n_i}$, the matrix $\Phi_i\in \mathbb{R}^{n\times n}$, and the scalar parameter $\gamma$ are to be designed to achieve exponential omniscience, defined below by extending the definition from \cite{park2017design}.
\begin{defi}\label{defconv}
    Consider the system \eqref{allsystem}, and a distributed observer with estimated state $z^i\in \mathbb{R}^n$ at each node. The distributed observer \eqref{obsi} achieves exponential omniscience if there exist $\beta\ge1$ and $c>0$ such that, for every node $i\in \mathcal{V}$, every initial condition, and all $t>0$,
    \begin{equation}\label{eq:exp_omniscience}
  \|z^i(t)-x(t)\|\le \beta\,e^{-ct}\,\big\| z(0)-\mathbf 1_N\otimes x(0)\big\|, 
\end{equation}
  where $z=\mathrm{col}\{z^1,\dots,z^N\}\in\mathbb{R}^{nN}$.
\end{defi}

Inspired by \cite{Wu2022}, we select the coupling matrix $\Phi_i$ as
\begin{equation}
    \Phi_i:=P_i^{-1}r_i,
    \label{Coupeling}
\end{equation}
with $r_i$ as in Lemma~\ref{lemL}, and $P_i=\mathrm{blkdiag}\big(I_{n_1}, \hdots, Q_i, \hdots, I_{n_N}\big)$, for some  $Q_i\in\mathbb{S}_{+}^{n_i}$. Furthermore, consider that observer \eqref{obsi} satisfies the assumption below. 
\begin{ass}\label{ass}
There exist $\mathcal{C}^1$ functions $k_i$, matrices $Q_i\in\mathbb{S}_{+}^{n_i}$, and constants $c_i>0$,  for $i\in\mathcal{V}$, satisfying
\begin{itemize}
  \item (A\ref{ass}.1) For all $(z^i_i,z^i_{-i},y_i)\in \mathcal{X}_i\times \mathcal{X}_{-i}\times \mathcal{Y}_i$, we have
  \small
  \begin{multline}
    \He\Big\{\Pt i\,\frac{\partial f_i}{\partial z^i_i}(z^i_i,z^i_{-i})
    +Q_i\,\frac{\partial k_i}{\partial z^i_i}(z^i_i,y_i)\Big\}\\
    \preceq-c_i\Pt i. \notag
  \end{multline}\normalsize
    \item (A\ref{ass}.2) $k_i\big(x_i,h_i(x_i)\big)=0, \quad \forall x_i\in \mathcal{X}_i $.
\end{itemize}
\end{ass}

\noindent
The constant $c_i$ is referred to as the local contraction rate, which characterizes the speed of convergence of the estimation of $x_i$ when the estimates of all the observers agree and $x_{-i}$ is perfectly estimated. The MPDI in (A\ref{ass}.1) is slightly different from the classical contraction condition of nonlinear systems \cite{slotine1996a}. This stems from the structure of the proposed $P_i$ for $i\in \mathcal{V}$, where each observer $j\in\mathcal{V}$ propagates an estimate $z_i^j$ of $x_i$ through the same vector field $f_i$, but only observer $i$ has access to the measurement $y_i$ and applies the correction $k_i$. Hence, $k_i$ must compensate not only for the error of observer $i$, weighted by $Q_i$, but also for the uncorrected contributions of the $N-1$ other observers, each weighted by $I_{n_i}$. This is reflected in (A\ref{ass}.1). Further details are provided in the proof of Lemma \ref{lem2}. For these reasons, we loosely refer to $Q_i$ as the contraction metric. The assumption (A\ref{ass}.2) is a common one for nonlinear observer design \cite{BERNARD2022}, indicating that no correction is needed when the output of the observer is identical to that of the system.  

Define the estimation error of node $i$ by $e^i:=x-z^i$ and the collective error by $e:=\mathrm{col}\{e^1,\dots,e^N\}$.  The error dynamics of node $i$ is given by
\begin{align*}
  \dot e^i&=\Psi_i(x,e^i)-\gamma \Phi_i\sum_{j=1}^N a_{ij}(e^i-e^j),
\end{align*}
with $\Psi_i(x,e^i):=f(x)-f(x-e^i)-E_i\,k_i(x_i-e^i_i,y_i)$.\\
The dynamics of the collective estimation error is given by
\begin{equation*}
  \dot e=\Psi(x,e)-\gamma P^{-1}(\mathcal R \mathcal L\otimes I_n)e ,
\end{equation*}
with  $\Psi(x,e)=\mathrm{col}\{\Psi_1(x,e^1),\dots,\Psi_N(x,e^N)\}$, $P=\operatorname{blkdiag}\{P_1,\dots,P_N\}$, and $\mathcal{R}$  as in Lemma~\ref{lemL}.

Consider the following candidate Lyapunov function $V=e^\top Pe$. Differentiating with respect to time and using the result of Lemma~\ref{lemL} for the digraph $\mathcal{G}$ yields
\begin{equation}\label{eq:Vdot}
  \dot V=2e^\top P\Psi(x,e)-\gamma\,e^\top(\hat{\mathcal L}\otimes I_n)\,e .
\end{equation}

Exploiting the strong connectivity of $\mathcal{G}$ and using the results of Lemma~\ref{lemL}, we consider the matrix $T=U\otimes I_n=[T_1\ T_2]$, with $U$ as in Lemma~\ref{lemL}. Using the following change of variable in \eqref{eq:Vdot}, $\tilde e:=T^\top  e=\mathrm{col}\{T_1^\top e, T_2^\top e\} :=\mathrm{col}\{\tilde e_1,\tilde e_2\}$, yields
\begin{equation}\label{iq:Vdot}
  \dot V = 2e^\top P\Psi(x,e)-\gamma\,\tilde{e}_2^\top (\Lambda_2\otimes I_n) \tilde{e}_2 .
\end{equation}
Denote by  $ \eta=\tfrac1{\sqrt N}\tilde e_1\in\mathbb R^n$ the average error, and by $ \theta=T_2\tilde e_2=\mathrm{col}\{\theta^1,\dots,\theta^N\}\in\mathbb R^{nN}$ the disagreement, with $ \sum_i \theta^i=0$ and $e = (\mathbf 1_N\otimes I_n)\,\eta + \theta$. 
Given the orthogonality of $U$, we have the identity $\|\tilde e_2\|=\|\theta\|$, which results in
\begin{equation}\label{iq:Vdot2}
  \dot V\leq 2e^\top P\Psi(x,e)-\gamma\,\lambda_2 \|\theta\|^2 .
\end{equation}

\noindent
In the remainder of the paper, $\sum_i$ and $\sum_{j\neq i}$ run from $1$ to $N$. With this notation, let us consider the following lemma, which will be useful in proving the main result.
\begin{lemma}
\label{lem2}
Consider system \eqref{allsystem} and the distributed observer \eqref{obsi}. Let Assumption \ref{ass:lip} and \ref{ass} hold. Then there exist positive constants $d_{\eta\theta}$ and $d_{\theta\theta}$ such that
\small
 \begin{align} \label{eq:resultlem2} \notag
     e^\top P\Psi(x,e) &\leq -\sum_{i}c_i(\eta_i+\theta^i_i)^\top\Pt i(\eta_i+\theta^i_i) \notag \\
     & \quad+ \sum_{i} (\lambda_{\max}(Q_i)+N-1) \sum_{j\ne i} \ell_{ij} \|\eta_i\| \|\eta_j\| \notag \\
     & \quad +d_{\eta\theta}\|\eta\|\|\theta\|+d_{\theta\theta}\|\theta\|^2 + N \sum_i \ell_{ii} \|\theta_i^i\|^2.
 \end{align}
\end{lemma}

\begin{proof}
    The proof is reported in the Appendix.
\end{proof}
We are now ready to state the main result.
\begin{theorem}\label{thmain}
    Consider the system \eqref{allsystem} satisfying Assumption~\ref{ass:lip}. Suppose that the communication digraph $\mathcal{G}$ is strongly connected. Consider the distributed observer \eqref{obsi} with the coupling matrix \eqref{Coupeling}. If Assumption~\ref{ass}  holds and if there exist $c, \mu, \varepsilon >0$, with $c \le \min_i c_i$ for all $i\in \mathcal{V}$, satisfying 
\begin{multline} \small
\label{C1}
  -2(c_i-c)\big(\lambda_{\min}(Q_i)+N-1\big)\\
  +\sum_{j\ne i}\Big[\at i^2\varepsilon\,\ell_{ij}+\frac{\ell_{ji}}{\varepsilon}\Big]\\
  \le-2\mu\at i; \quad \forall i\in \mathcal{V},
\end{multline}
then there exists $\gamma^\star >0$ such that, if $\gamma\ge\gamma^\star$, the  distributed observer in \eqref{obsi} achieves exponential omniscience with a convergence rate of at least $c$.
\end{theorem}


\begin{proof}
\noindent
Consider the candidate Lyapunov function $V=e^\top P e$ with the derivative in \eqref{eq:Vdot}. The goal is to show that $\dot V + 2c V \leq 0$. Using the upper bound in \eqref{iq:Vdot2} and expanding the left-hand side in terms of $\eta$ and $\theta$ yields

\small{
\begin{align} \label{eq:vdot2}
    \dot V + 2c V &\leq  2e^\top P\Psi(x,e)-\gamma\,\lambda_2 \|\theta\|^2 \notag \\
    &\quad+ 2c \sum_i\Big[(\eta_i+\theta^i_i)^\top Q_i(\eta_i+\theta^i_i)+\sum_{j\ne i}\|\eta_i+\theta^j_i\|^2\Big] \notag\\
    &= 2e^\top P\Psi(x,e)+2c \sum_i\eta_i^\top\Pt i\eta_i \notag \\
    &\quad+4c\sum_i\eta_i^\top\big(Q_i-I_{n_i}\big)\theta^i_i
  +2c\sum_i(\theta^i_i)^\top Q_i\theta^i_i \notag\\
  &\quad +\,2c\|\theta\|^2 - 2c\sum_i\|\theta^i_i\|^2-\gamma\,\lambda_2 \|\theta\|^2 .
\end{align}
}


\normalsize
\noindent
\underline{Step 1:} Upper-bounding $\dot V+2cV$\\
Substituting the result of Lemma \ref{lem2} in \eqref{eq:vdot2} yields
{\small
\begin{align} \label{eq:vdot3}
   \dot V + 2c V &\leq   -2\sum_i c_i(\eta_i+\theta^i_i)^\top\Pt i(\eta_i+\theta^i_i) \notag \\
     & + 2\sum_{i} (\lambda_{\max}(Q_i)+N-1) \sum_{j\ne i} \ell_{ij} \|\eta_i\| \|\eta_j\| \notag \\
     &+ 2c\sum_i\eta_i^\top\Pt i\eta_i \notag \\
    &+4c\sum_i\eta_i^\top\big(Q_i-I_{n_i}\big)\theta^i_i +2c\sum_i(\theta^i_i)^\top Q_i\theta^i_i \notag \\
  & +2c\|\theta\|^2-2c\sum_i\|\theta^i_i\|^2 -\gamma\,\lambda_2 \|\theta\|^2 \notag\\
  &+2d_{\eta\theta}\|\eta\|\|\theta\|+2d_{\theta\theta}\|\theta\|^2 + 2N \sum_i \ell_{ii} \|\theta_i^i\|^2.
\end{align}
}
\normalsize
\noindent
Using Young's inequality on $\sum_i (\lambda_{\max}(Q_i)+N-1) \sum_{j\ne i} \ell_{ij} \|\eta_i\| \|\eta_j\|$ yields
{\small
\begin{align} \label{eq:vdot3b}
   \dot V + 2c V &\leq   -2\sum_i c_i(\eta_i+\theta^i_i)^\top\Pt i(\eta_i+\theta^i_i) \notag \\
     & \quad+ \sum_i\|\eta_i\|^2\sum_{j\ne i}\Big[\at i^2\varepsilon\,\ell_{ij}+\frac{\ell_{ji}}{\varepsilon}\Big] \notag\\
     & \quad+ 2c\sum_i\eta_i^\top\Pt i\eta_i \notag \\
  & \quad +4c\sum_i\eta_i^\top\big(Q_i-I_{n_i}\big)\theta^i_i+2c\sum_i(\theta^i_i)^\top Q_i\theta^i_i \notag \\
  & \quad+2c\|\theta\|^2-2c\sum_i\|\theta^i_i\|^2 -\gamma\,\lambda_2 \|\theta\|^2 \notag\\
  &\quad +2d_{\eta\theta}\|\eta\|\|\theta\|+2d_{\theta\theta}\|\theta\|^2 + 2N \sum_i \ell_{ii} \|\theta_i^i\|^2.
\end{align}
}\normalsize

\noindent
Substituting \eqref{C1} in \eqref{eq:vdot3b} yields
{\small
\begin{align} \label{eq:vdot4}
   \dot V + 2c V &\leq   -2\mu\min_i\at i\,\|\eta\|^2  \notag \\
   & \quad- 4\sum_i \eta_i^\top\Big[(c_i-c)Q_i+\big(c+(N-1)c_i\big)I_{n_i}\Big]\theta^i_i \notag\\
     &\quad - 2\sum_i (\theta^i_i)^\top\Big[(c_i-c)Q_i+\big((N-1)c_i+c \notag\\
     &\quad -N\ell_{ii}\big)I_{n_i}\Big]\theta^i_i + 2d_{\eta\theta}\|\eta\|\|\theta\| \notag\\
     & \quad  + 2\big(d_{\theta\theta}+c\big)\|\theta\|^2
      - \gamma\lambda_2\|\theta\|^2 . \notag\\
 &\leq   -2\mu\min_i\at i\,\|\eta\|^2  \notag \\
   &\quad+ 4\sum_i\Big[(c_i - c)\,\lambda_{\max}(Q_i) + c \notag \\
   & \quad + (N-1)c_i\Big]\|\eta_i\|\,\|\theta^i_i\| + 2d_{\eta\theta}\|\eta\|\|\theta\| \notag\\
   &\quad+ 2\sum_i\Big[- (c_i - c)\,\lambda_{\min}(Q_i)  - (N-1)c_i - c  \notag\\
   &\quad + N\ell_{ii} \Big]\|\theta^i_i\|^2
      + 2\big(d_{\theta\theta}+c\big)\|\theta\|^2 - \gamma\lambda_2\|\theta\|^2.
\end{align}
} \normalsize

\noindent
Pulling out the maxima over $i$ and using the Cauchy-Schwarz inequality gives
\begin{small}
    \begin{align} \label{eq:vdot7} 
   \dot V + 2c V &\leq   -2\mu\min_i\at i\,\|\eta\|^2
      + 2\tilde d_{\eta\theta}\|\eta\|\|\theta\| \notag\\
   &\quad+ 2\tilde d_{\theta\theta}\|\theta\|^2
      - \gamma\lambda_2\|\theta\|^2 ,
\end{align}
\end{small}

with
{\small
\begin{align*}
  \tilde d_{\eta\theta} &= d_{\eta\theta} + 2\max_i\Big[(c_i - c)\,\lambda_{\max}(Q_i) + c + (N-1)c_i\Big],\\
  \tilde d_{\theta\theta} &= d_{\theta\theta} + c\\
  &\quad+ \Big[\max_i\Big(N\ell_{ii} - (N-1)c_i - c - (c_i - c)\,\lambda_{\min}(Q_i)\Big)\Big]_+ .
\end{align*}
}
\normalsize
\noindent
\underline{Step 2:} Finding a lower bound for $\gamma$\\
Rewrite \eqref{eq:vdot7} as
\begin{equation*}
  \dot V+2cV\le-\begin{pmatrix}\|\eta\|\\\|\theta\|\end{pmatrix}^{\!\top}
  \mathcal M\begin{pmatrix}\|\eta\|\\\|\theta\|\end{pmatrix},
\end{equation*}
with
\begin{equation*}
  \mathcal M=\begin{pmatrix}2\mu\min_i\at i&-\tilde d_{\eta\theta}\\[2pt]
  -\tilde d_{\eta\theta}&\gamma\lambda_2-2\tilde d_{\theta\theta}\end{pmatrix}.
\end{equation*}

\noindent
It is enough for $\mathcal{M} \succeq 0$  for $\dot V\leq -2cV$. By the Schur complement, this is achieved if and only if
\begin{equation*}
  \gamma\lambda_2-2\tilde d_{\theta\theta}-\frac{\tilde d_{\eta\theta}^{\,2}}{2\mu\min_i\at i}\ge0 ,
\end{equation*}
leading to
\begin{equation}
    \gamma\ \ge\ \underbrace{\frac1{\lambda_2}\Big(2\tilde d_{\theta\theta}+\frac{\tilde d_{\eta\theta}^{\,2}}{2\mu\min_i\at i}\Big)}_{:=
  \gamma^\star}. 
  \label{gamma_star}
\end{equation}
\noindent
Finally, the estimation error satisfies 
\begin{equation}
    \|z^i(t)-x(t)\| \leq \|e(t)\| \leq \sqrt{\frac{\lambda_{\max}(P)}{\lambda_{\min}(P)} }\exp{(-ct)}\|e(0)\|. 
\end{equation}
\noindent
This ends the proof of the main result.
\end{proof}


\begin{remark}
Condition (\ref{C1}) complements (A\ref{ass}.1). While (A\ref{ass}.1) ensures 
the contraction of the estimation error with respect to the state of node $i$ only, 
(\ref{C1}) requires the resulting margin $c_i - c$ to be large enough to 
dominate the physical interconnections between node $i$ and the other nodes, 
quantified by $\ell_{ij}$ and $\ell_{ji}$, with $j \neq i$. This can be interpreted as a form of small-gain condition. In fact, \eqref{C1} with (A\ref{ass}.1) and (A\ref{ass}.2) allows for the contraction metric $Q_i$ and correction term $k_i$ for each node to be designed independently from the others, provided the knowledge of common constants $c$, $\mu$, $\varepsilon$. In contrast, computing $\gamma^\star$ in \eqref{gamma_star} requires information from all nodes, namely the local contraction rates $c_i$, and the extreme eigenvalues $\lambda_{\min}(Q_i)$ and $\lambda_{\max}(Q_i)$. Thus, while the implementation of the proposed distributed observer is fully decentralized, its design is only partially decentralized. A fully decentralized design, in which each node selects its own 
coupling gain from local information only, will be the subject of future work.
\end{remark}


\section{Learning Correction Terms and Contraction Metrics}
\label{sec:learning}
\noindent 
Finding the contraction metric and the correction term requires solving the MPDI, which is challenging. Therefore, we use a PINN to learn both simultaneously. Given the local nature of the design in (A2.1)-(A2.2) and \eqref{C1}, $k_i$ and $Q_i$ for each $i\in\mathcal{V}$ can be learned independently of the other nodes. Particularly,  the contraction metric is parametrized by a Cholesky-like decomposition
\begin{equation}
    \hat{Q}_i = G_i G_i^\top+ \varrho I_{n_i}, 
    \label{eq:p}
\end{equation}
where $G_i$ is a lower triangular matrix whose entries are learnable parameters and $\varrho> 0$ is a small constant.
The following structure is adopted for the correction term to satisfy (A\ref{ass}.2) by design
\begin{equation}
    \hat{k}_i(z_i^i,y_i,\vartheta_i)= \hat{K}_i(z_i^i,\vartheta_i)(h_i(z_i^i)-y_i),
\end{equation}
where $\hat{K}_i(z_i^i,\vartheta_i)\in\mathbb{R}^{n_i\times p_i}$ is parametrized by a feedforward neural network. 
\begin{equation}
\label{eq:mlpk}
\hat{K}_i(z_i^i,\vartheta_i) = W_H^{i} Z_{H-1}^{i}  \circ \dots \circ \sigma_1(Z_0^{i} ) + b_H^{i} ,
\end{equation}
\noindent
where $Z_l^{i} (Z_{l-1}^{i} )=\sigma_l(W_l^{i} Z_{l-1}^{i} +b_l^{i} )$ is the output of each layer $l$, for $l=1,...,H$, where $H$ is the number of hidden layers, and $Z_0^{i} =z_i^i$.\\
We allow $ c_i$ to be learned to help balance the satisfaction of both (A2.1) and \eqref{C1} by choosing the observer's overall desired convergence rate $c$ and setting
\begin{equation}
   c_i = c + \mathrm{softplus}_1(\rho_i),
\end{equation}
where $\rho_i$ is a learnable parameter. 

\noindent
Each local observer is trained independently on $\mathcal{T}_i=\{z_i^{[s]},y_i^{[s]}\}_{s=1}^{N_s}$ composed of $N_s$ samples generated by sampling $\mathcal{X}\times\mathcal{Y}_i$, for each $i\in \mathcal{V}$. \\
The contraction metric $\hat{Q}_i$ and the observer's correction term $\hat{k}_i$  are optimized concurrently by minimizing the following physics-based loss reflecting the conditions for the convergence of the proposed distributed observer:
{\small
\begin{equation*}
L^i(\vartheta_i,G_i,\rho_i)=w_1 L^i_{\mathrm{1}}(\vartheta_i,G_i,\rho_i)+w_2\,L^i_{\mathrm{2}}(G_i,\rho_i)+w_{3}\,L^i_{3}(G_i),
\label{totalLoss}
\end{equation*}
}
where $w_1$, $w_2$, and $w_3$ are hyperparameters to be chosen to balance the contribution of each loss. The individual loss functions are given by
{\small
\begin{align*}
L^i_{\mathrm{1}}(\vartheta_i,G_i,\rho_i) &= \mathbb{E}_{\mathcal{T}_i}\Big[\mathrm{softplus}_\varsigma\big(\lambda_{\max}(B_i)\big)\Big],\\
L^i_2 (G_i,\rho_i) &= \mathrm{softplus}_\varsigma\big(\mu-C_i\big),\\
L^i_3 (G_i) &= \mathrm{softplus}_\varsigma\big(\epsilon-\lambda_{\min}(\hat{Q}_i)\big),
\end{align*}
}
for some positive margin $\epsilon$, and $B_i$ and $C_i$ given by
{\small
\begin{align*}
B_i &:= \mathrm{He}\Big\{\PtHat i\,\frac{\partial f_i}{\partial x_i}+\hat{Q}_i\,\frac{\partial \hat k_i}{\partial x_i}\Big\}\\
&\qquad+c_i\PtHat i,
\end{align*}}
{\footnotesize
\begin{align*}
C_i &:= \frac{(c_i-c)\big(\lambda_{\min}(\hat{Q}_i)+N-1\big)}{\atHat i}\\
&\quad-\frac{1}{2}\sum_{j\ne i}\Big[\atHat i\,\varepsilon\,\ell_{ij}+\frac{\ell_{ji}}{\varepsilon\,\atHat i}\Big].
\end{align*}
}

\begin{remark}
Since the loss promotes (A\ref{ass}.1) and \eqref{C1} only on a finite set of samples, the learned $\hat{k}_i$ and $\hat{Q}_i$ may satisfy them only approximately. A violation of (A\ref{ass}.1) amounts to a smaller contraction rate $c_i$, which in turn reduces the margin in \eqref{C1}. After training, both conditions are checked on a validation dataset. Due to space limitations, a formal and detailed proof of convergence in the presence of learning errors is left for an extended version of this work.
\end{remark}


\section{Numerical Examples}
\label{sec:sim}
\noindent
To illustrate the performance of the proposed distributed observer, we consider two examples: a power grid and a network of interconnected Genesio–Tesi systems. The latter belongs to the class of systems of \cite{Wu2022}, allowing a fair comparison with their distributed high-gain observer (DHG).
\subsection{Power grid}
\begin{figure}[t]
    \centering
    \includegraphics[width=0.8\linewidth]{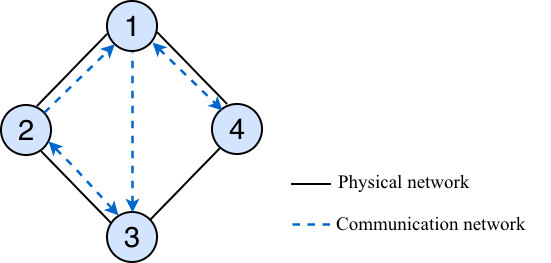}
    \caption{Physical and communication graph of the power grid system}
    \label{fig:commgraph}
\end{figure}

Consider a power grid of four synchronous generators, described by the swing equations adapted from  \cite{trip2016internal}, over the physical and communication graph in Fig.~\ref{fig:commgraph}:\\
$
\left\{
\begin{aligned}
\dot{x}_{i1} &= x_{i2} \\
\dot{x}_{i2} &= \frac{1}{m_i}\Big(u_i - d_i\,x_{i2} - \sum_{j\neq i} b_{ij}\sin\left(x_{i1}-x_{j1}\right)\Big)  \\
y_i &= x_{i1},
\label{swingi} \notag
\end{aligned}\right.
$
\\
where $x_{i1}$ and $x_{i2}$ are the rotor angle and the frequency deviation of generator $i$, and $m_i$, $d_i$ and $u_i$ are its inertia, damping, and power injection, respectively; with $m=\{5.22,3.98,4.49,4.22\}$, $d=\{1.60,1.22,1.38,1.42\}$, and $u=\{0.50,-0.25,0.40,-0.65\}$. The generators are coupled through the lines of a physical network in the form of a ring undirected graph with weights $b_{ij}=b_{ji}$, such that $b_{12}=2.56$, $b_{23}=3.31$, $b_{34}=1.66$, and $b_{41}=2.10$. The communication digraph has unit weights; the left eigenvector associated with the zero eigenvalue of the Laplacian is $r=[0.8 \ 1.6 \ 0.8 \ 0.8]$, and $\lambda_2=1.6$.

A feedforward neural network of 5 layers with 40 neurons in each layer with a tanh activation function is used to characterize the correction term $k_i$. The correction term and contraction metric of each local observer were trained independently using the dataset $\mathcal{T}_i$ and validated on $\mathcal{U}_i$, both sampled from $\mathcal{X}\times \mathcal{Y}_i=([-\pi, \pi]\times[-3, 3])^4\times[-\pi, \pi]$ with $8000$ data points for training, $1600$ for validation, and a batch size of 200. The training was performed using the Adam optimizer for 400 epochs, then L-BFGS \cite{byrd1995limited} for 200 epochs to refine the training.
We select $c=0.5$, $\mu=0.1$, $\varepsilon=1$, $\varsigma=10$, and $\varrho=\epsilon=0.01$. The learned contraction rates are $c_1=2.872, c_2=4.060, c_3=3.313, c_4=2.801$, 
and the minimum coupling gain $\gamma^\star= 185.72$.
\begin{figure}
    \centering
    \includegraphics[width=0.48\linewidth]{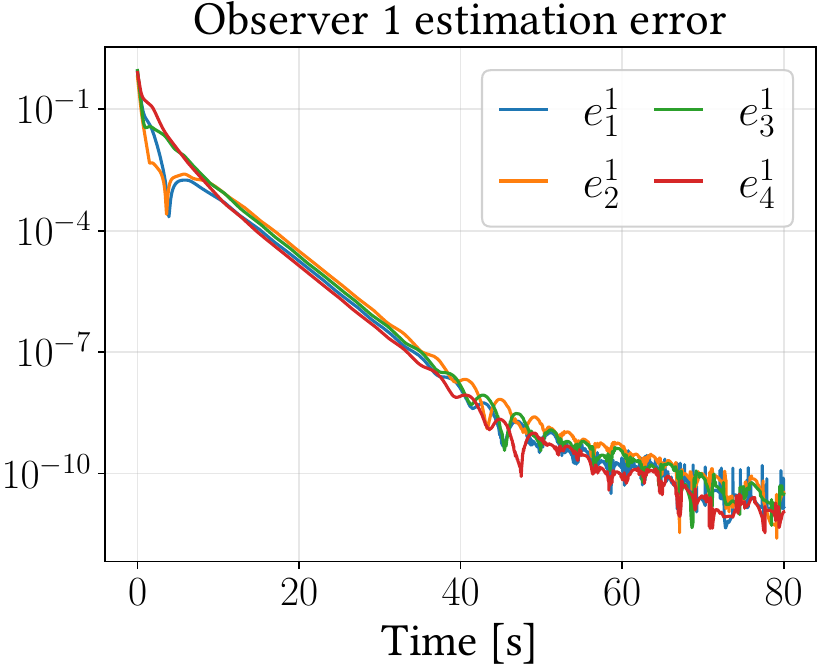}     \includegraphics[width=0.48\linewidth]{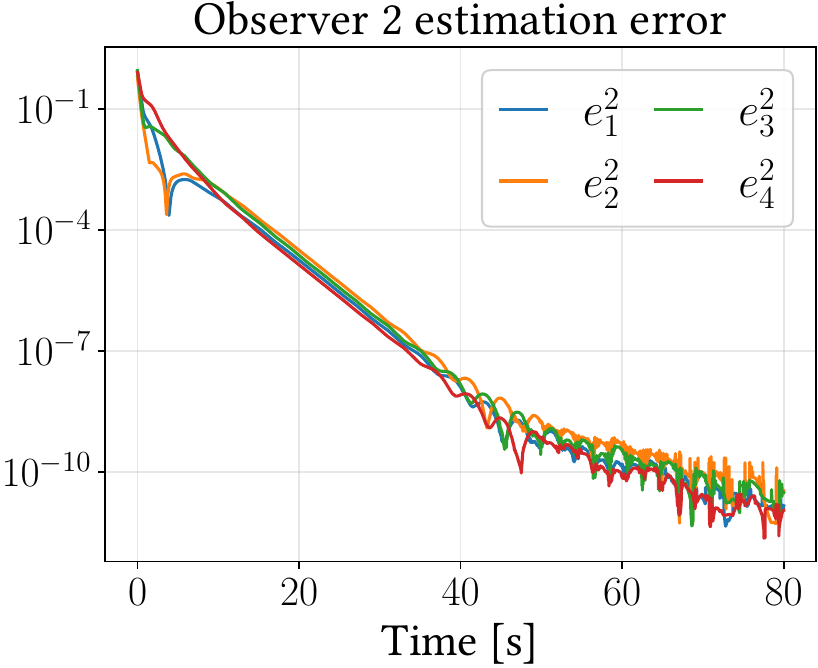}\\
    \includegraphics[width=0.48\linewidth]{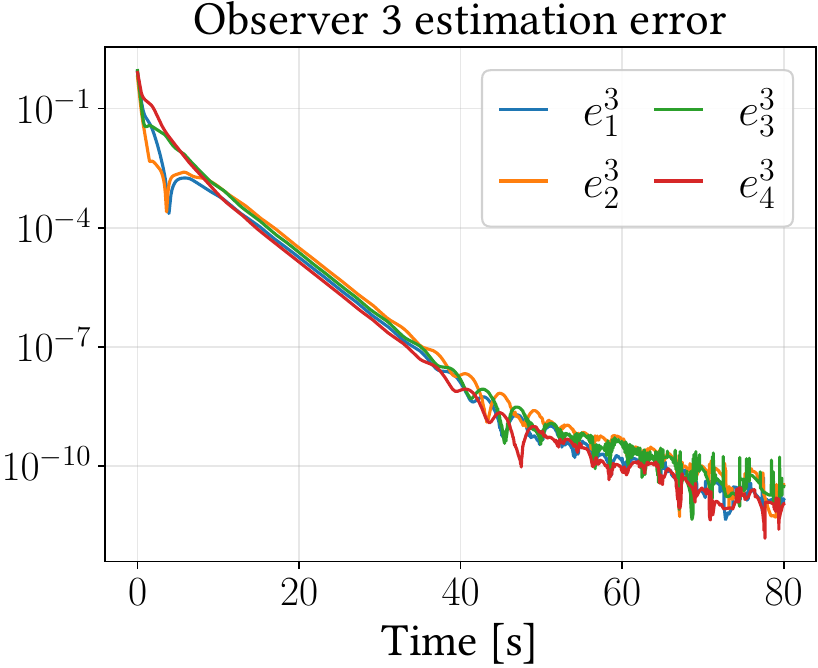}    \includegraphics[width=0.48\linewidth]{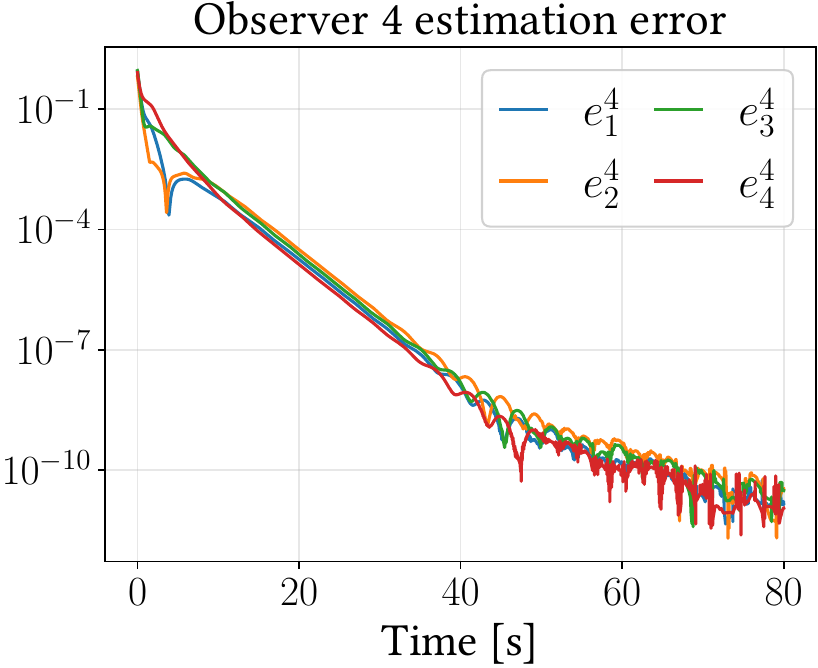}
    \vspace{-0.2cm}
    \caption{Estimation error of the power grid system using the proposed distributed learning-based observer in log scale.}
    \label{fig:errorlog}
\end{figure}

\begin{figure}
    \centering
    \includegraphics[width=0.48\linewidth]{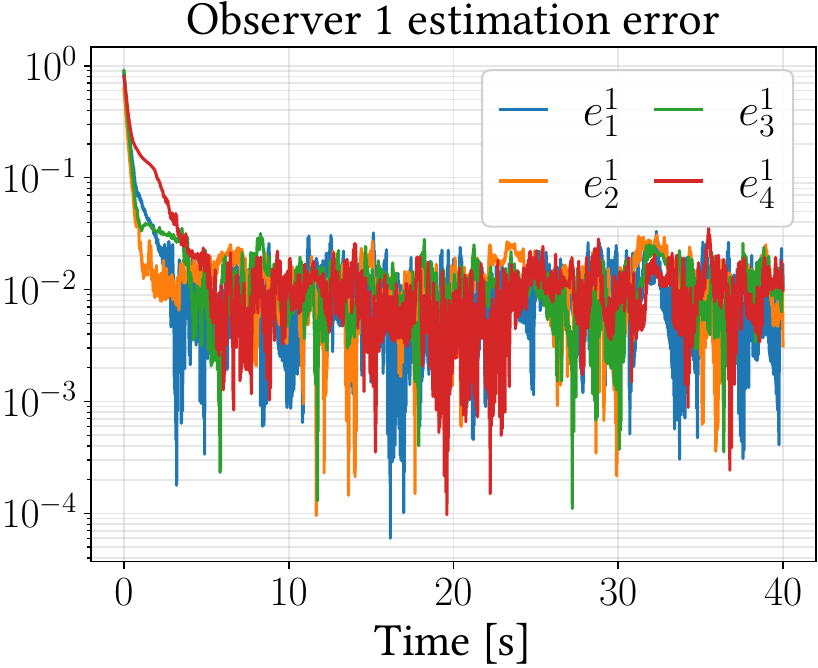}     \includegraphics[width=0.48\linewidth]{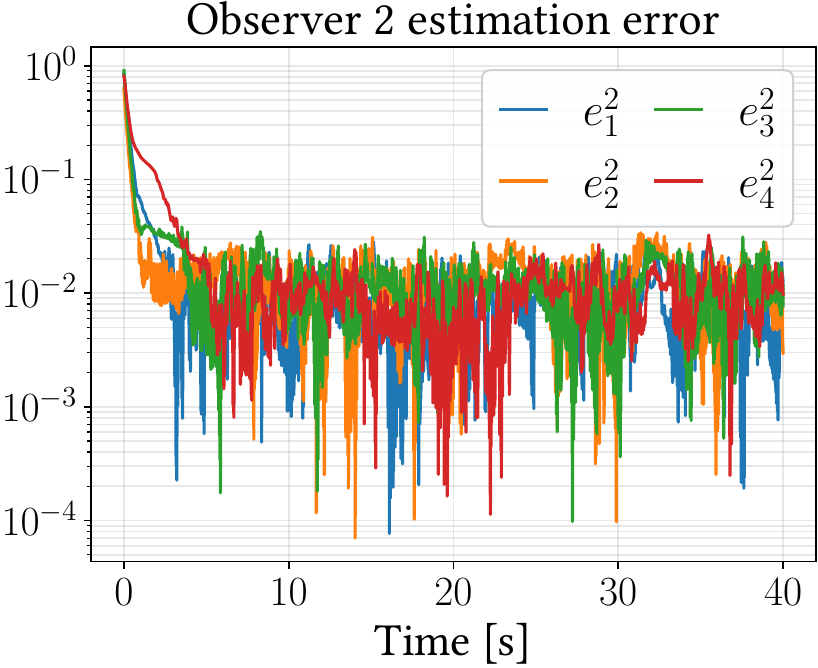}\\
    \includegraphics[width=0.48\linewidth]{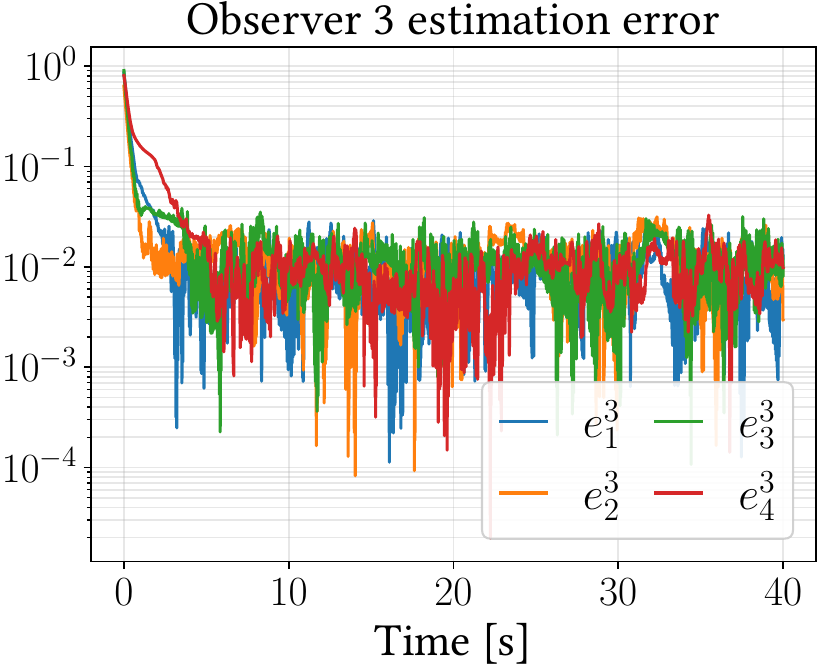}    \includegraphics[width=0.48\linewidth]{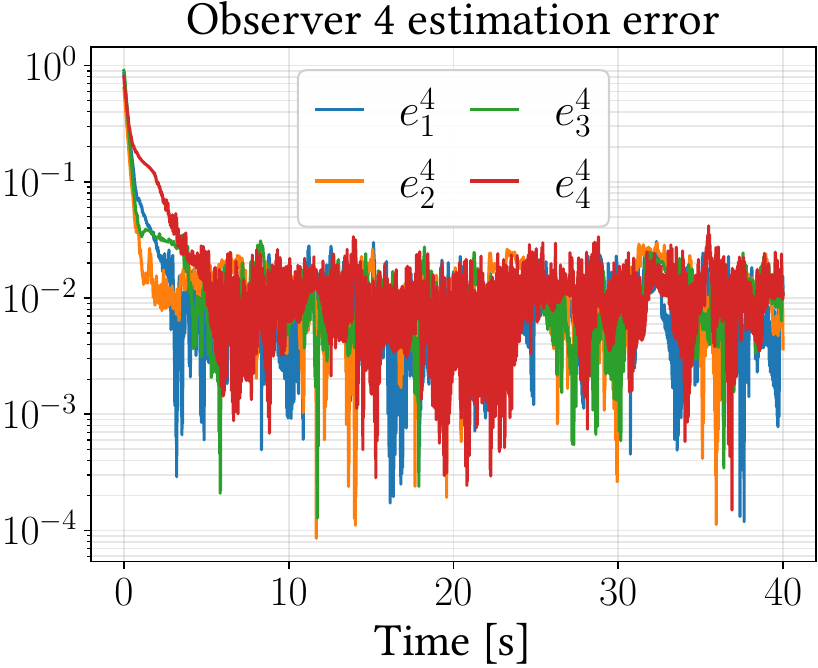}
    \vspace{-0.2cm}
    \caption{Estimation error of the power grid system using the proposed distributed learning-based observer in log scale in the presence of measurement noise.}
    \label{fig:errorlognoise}
\end{figure}
\noindent
An initial condition of  $z^i(0)=\mathbf{0}_{8\times1}$ is considered for each observer while $x(0)$ is randomly  generated from $([-0.9, 0.9]\times[-0.4, 0.4])^4$. The estimation error of the observer at each node is depicted on a log scale in Fig. \ref{fig:errorlog}. It is clear from the error plots that we have an exponential convergence of the estimation error, where the error reaches $10^{-10}$. Furthermore, we assess the performance of the proposed observer in the presence of zero-mean white Gaussian measurement noise with standard deviation $\upsilon = 0.1$. It can be seen in Fig. \ref{fig:errorlognoise} that the estimation error converges to a neighborhood of the origin. The total steady-state root mean square error (RMSE) of the proposed distributed observer from $ 5$ s to $ 40$ s is $7.205\times 10^{-3}$.

\subsection{Interconnected Genesio–Tesi systems}
\noindent
 Consider four interconnected Genesio–Tesi systems \cite{genesio1992harmonic}
$$
\left\{
\begin{aligned}
\dot x_{i1} &= x_{i2},\\
\dot x_{i2} &= x_{i3},\\
\dot x_{i3} &= -\alpha_{i}\,x_{i1} - 2.92\,x_{i2} - 1.2\,x_{i3} + x_{i1}^{2}\\
              & \quad + \sum_{j<i} b_{ij}\,\bigl(x_{j1}-x_{i1}\bigr),\\
y_i &= x_{i1},
\end{aligned}
\right.
$$
with $\alpha= \{6.0,\,5.6,\,6.2,\,5.8\},\
b_{i,i-1} = 0.05 $ for $i=2,3,4,$ and $\ \ b_{ij}=0 \text{ otherwise}.$ The same communication digraph as the power grid example is considered. We use the same neural network architecture, training procedure, and hyperparameters as in the previous example, with the datasets $\mathcal{T}_i$  and $\mathcal{U}_i$ sampled from $\mathcal{X}\times\mathcal{Y}_i=\bigl([-9,\,9]\times[-11,\,11]\times[-19,\,19]\bigr)^4\times[-9,\,9]$. The learned contraction rates are $c_1=1.153$, $c_2=1.409$, $c_3=1.407$, $c_4=1.372$, and the minimum coupling gain is $\gamma^\star=1839.13$. We take $z^i(0)=\mathbf{0}_{12\times1}$ and $x(0)$ randomly selected from $([-2,2]\times[-3,3]\times[-5,5])^4$.  For the DHG, we select a high gain parameter as $\kappa=3$, and the coupling gain as $\gamma=\gamma^\star$. 

\begin{figure}
    \centering
    \includegraphics[width=0.98\linewidth]{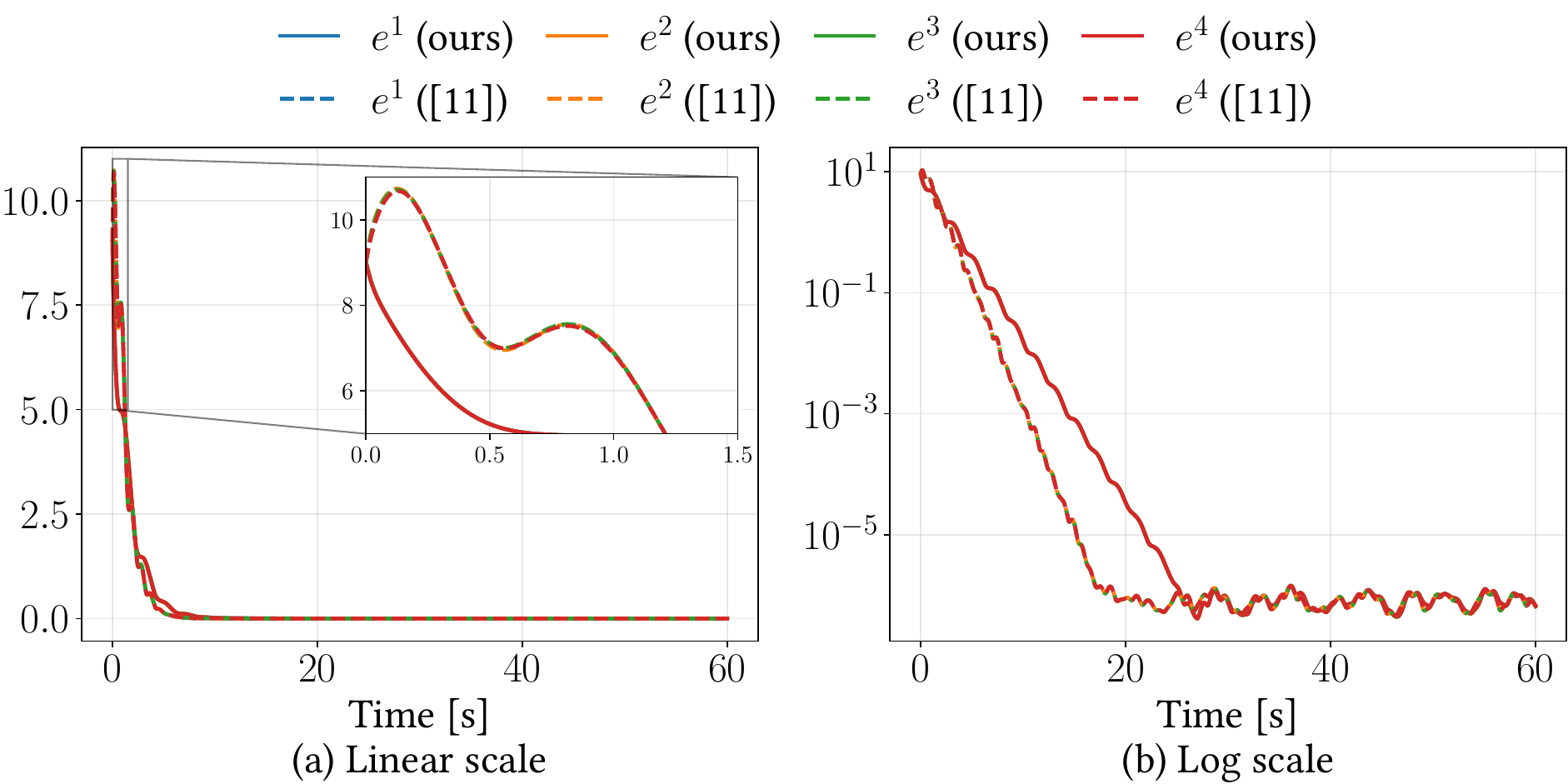}
    \vspace{-0.2cm}
    \caption{Estimation error of the Genesio-Tesi interconnected system using the learning contraction observer and the DHG of \cite{Wu2022}. }
    \label{fig:GT error}
\end{figure}

\begin{figure}
    \centering
    \includegraphics[width=0.98\linewidth]{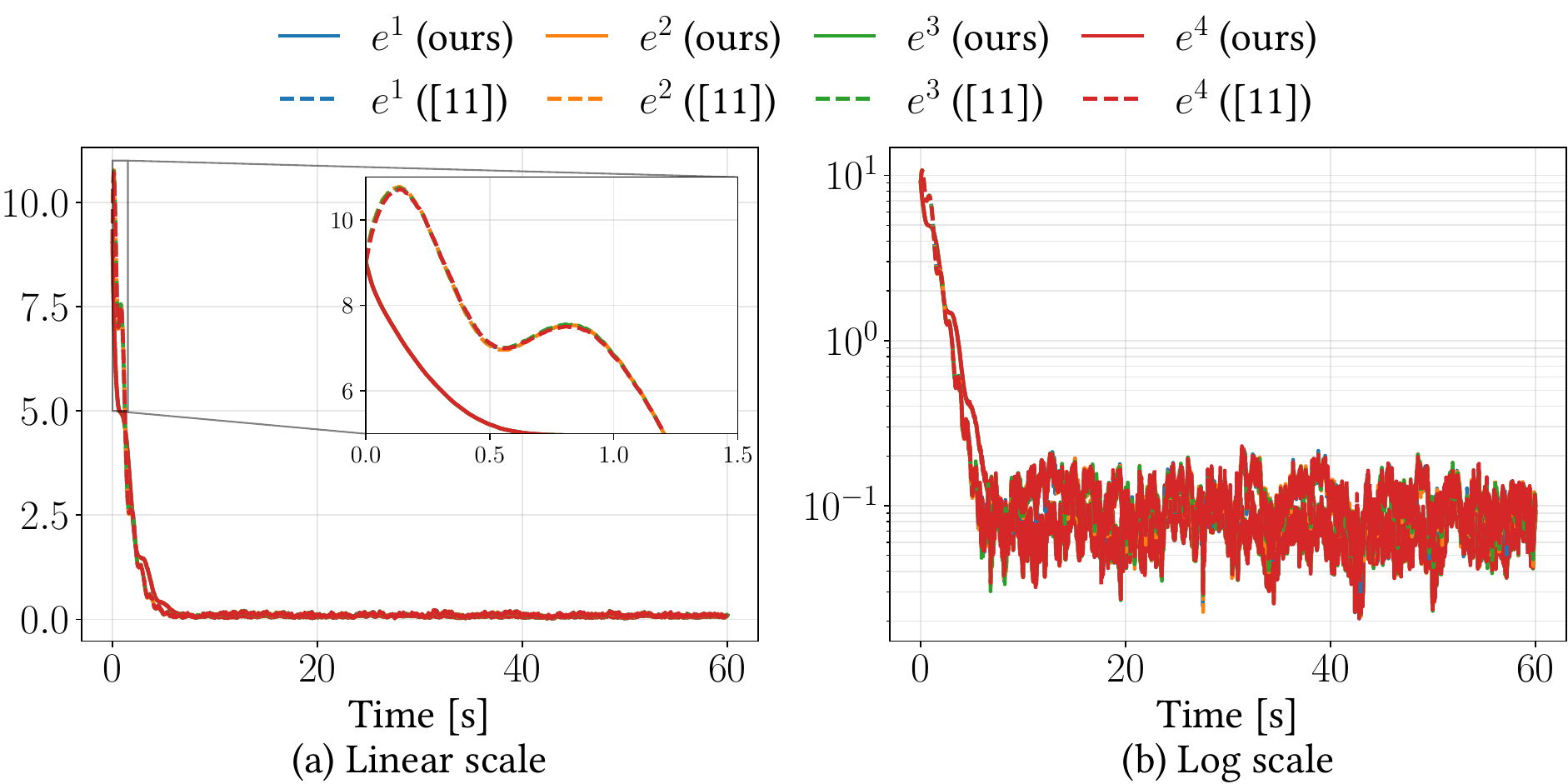}
    \vspace{-0.2cm}
    \caption{Estimation error of the Genesio-Tesi interconnected system using the learning contraction observer and the DHG of \cite{Wu2022} in the presence of measurement noise. }
    \label{fig:GT error_noise}
\end{figure}
\noindent
The estimation errors using our proposed learning-based contraction observer and the DHG observer are illustrated in Fig. \ref{fig:GT error} in both linear and log scales. One can see that the DHG converges faster than our proposed observer, while exhibiting some peaking phenomena; yet the steady-state RMSE of both methods for the last $ 30$ s are comparable: $2.40\times10^{-7}$ for DHG vs $2.422\times10^{-7}$ for ours. The performance of both distributed observers is evaluated under zero-mean white Gaussian measurement noise with a standard deviation $\upsilon=0.3$, and the results are illustrated in Fig. \ref{fig:GT error_noise}. Both observers converge to a neighborhood of the origin with an RMSE of $3.25\times 10^{-2}$ for the DHG against $1.93\times 10^{-2}$ for our proposed distributed observer.  
\section{conclusion}
\label{sec:conclusion}
The present paper proposed a distributed learning-based contraction observer for a general class of smooth autonomous nonlinear systems. The proposed observer hinges on a contraction argument that removes any structural requirement for the nonlinear dynamics or the interaction between the nodes. Further conditions were derived to ensure that the proposed distributed observer achieves exponential omniscience. In the proposed observer, the design of the local observer's correction term and the associated contraction metric was fully decentralized. These quantities are jointly learned using a physics-informed neural network that embeds the necessary convergence conditions.  
The minimum required coupling gain is computed based on a few scalar quantities from all nodes, namely their local contraction rates and the extreme eigenvalues of their contraction metrics.
Future work will focus on proposing a fully decentralized design and extending the approach to non-autonomous interconnected nonlinear systems. 
\section*{Acknowledgment}
This work was supported by the Knut and Alice Wallenberg Foundation. Generative AI tools were used to improve the clarity of presentation and aid with coding. The authors reviewed all AI-assisted output and take full responsibility for the content of the present manuscript.

\noindent 
\bibliographystyle{unsrt}
\bibliography{ref.bib}

\section*{APPENDIX: Proof of Lemma ~\ref{lem2} }
\noindent
    First, we expand $e^\top P\Psi(x,e)$ in terms of $\eta$ and $\theta$:
{\small
    \begin{align*}
  e^\top P\Psi(x,e)&= \sum_i(\eta + \theta^i)^\top P_i\,\Psi_i(x, \eta + \theta^i) \notag\\
  &= \sum_i\Big\{(\eta_i+\theta^i_i)^\top Q_i\big[f_i(x)-f_i(x-\eta-\theta^i)\\
  &\qquad\qquad-k_i(x_i-\eta_i-\theta^i_i,y_i)\big]\\
  &\quad+\sum_{j\ne i}(\eta_i+\theta^j_i)^\top\big[f_i(x)-f_i(x-\eta-\theta^j)\big]\Big\} \notag\\
  & =\sum_i(\eta_i+\theta^i_i)^\top\Big\{\Pt i\big[f_i(x_i,x_{-i})\\
  &\qquad-f_i(x_i-\eta_i-\theta^i_i,\,x_{-i})\big]\\
  & \qquad -Q_i\,k_i(x_i-\eta_i-\theta^i_i,y_i)\Big\}+ J(x, \eta, \theta),
\end{align*}
}

with
{\small
\begin{align*}
    J(x,\eta, \theta) &= -N\sum_{i}(\theta^i_i)^\top\big[f_i(x_i,x_{-i})-f_i(x_i-\eta_i-\theta^i_i,\,x_{-i})\big]\\
 &+\sum_{i}(\eta_i+\theta^i_i)^\top Q_i\big[f_i(x_i-\eta_i-\theta^i_i,\,x_{-i})\\
  &\qquad-f_i(x_i-\eta_i-\theta^i_i,\,x_{-i}-\eta_{-i}-\theta^i_{-i})\big]\\
  &+\sum_{i}\sum_{j\ne i}(\eta_i+\theta^j_i)^\top\big[f_i(x_i-\eta_i-\theta^i_i,\,x_{-i})\\
  &\qquad-f_i(x_i-\eta_i-\theta^j_i,\,x_{-i})\big]\\
  &+\sum_{i}\sum_{j\ne i}(\eta_i+\theta^j_i)^\top\big[f_i(x_i-\eta_i-\theta^j_i,\,x_{-i})\\
  &\qquad-f_i(x_i-\eta_i-\theta^j_i,\,x_{-i}-\eta_{-i}-\theta^j_{-i})\big].
\end{align*}
}
\normalsize
\noindent
\underline{Step 1:} Exploiting the contraction-like condition (A\ref{ass}.1)\\
Using the fundamental theorem of calculus and the fact that $k_i(x_i,h_i(x_i))=0$, we establish the following identities:
{\small
$$  f_i(x_i,x_{-i})-f_i(x_i- e^i_i,x_{-i})=\int_0^1\frac{\partial f_i}{\partial x_i}(x_i- e^i_i+s e^i_i,x_{-i})\,ds\; \times e^i_i, $$
$$
  k_i(x_i-e^i_i,y_i)=-\int_0^1\frac{\partial k_i}{\partial x_i}(x_i -e^i_i+se^i_i,y_i)\,ds \times e^i_i,
$$
}
\normalsize
with  $e^i_i=\eta_i+\theta_i^i$. The above identities combined with (A\ref{ass}.1) lead to
{\small
 \begin{align} \label{eq:proof1}
     e^\top P\Psi(x,e) &\leq -\sum_ic_i(\eta_i+\theta^i_i)^\top\Pt i(\eta_i+\theta^i_i) \notag \\
     & + J(x,\eta, \theta).
 \end{align}
} \normalsize
\noindent
\underline{Step 2:} Upper-bounding  $J(x,\eta, \theta)$\\
Using the Lipschitz property of $f_i$, we get
\begin{equation*}
J(x,\eta, \theta) \le J_{\eta\eta}(x,\eta) + J_{\eta\theta}(x,\eta, \theta) + J_{\theta\theta}(x,\theta),
\end{equation*}
with
\begin{align}
J_{\eta\eta} &= \sum_i \big(\lambda_{\max}(Q_i)+N-1\big)\sum_{j\ne i}\ell_{ij}\,\|\eta_i\|\,\|\eta_j\|, \label{eq:Jetaeta}\\[4pt]
J_{\eta\theta} &= (2N-1)\sum_i \ell_{ii}\,\|\eta_i\|\,\|\theta^i_i\|
                + \sum_i \ell_{ii}\,\|\eta_i\|\sum_{j\ne i}\|\theta^j_i\| \notag\\
&\quad+ \sum_i \lambda_{\max}(Q_i)\,\|\eta_i\|\sum_{j\ne i}\ell_{ij}\,\|\theta^i_j\|\notag \\
&\quad+ \sum_i \lambda_{\max}(Q_i)\,\|\theta^i_i\|\sum_{j\ne i}\ell_{ij}\,\|\eta_j\| \notag \\
&\quad+ \sum_i \|\eta_i\|\sum_{j\ne i}\sum_{m\ne i}\ell_{im}\,\|\theta^j_m\| \notag \\
&\quad+ \sum_i\sum_{j\ne i}\|\theta^j_i\|\sum_{m\ne i}\ell_{im}\,\|\eta_m\|,\label{eq:Jetatheta} \\[4pt]
J_{\theta\theta} &= N\sum_i \ell_{ii}\,\|\theta^i_i\|^2
                  + \sum_i \ell_{ii}\sum_{j\ne i}\|\theta^j_i\|^2 \notag \\
&\quad+ \sum_i \ell_{ii}\,\|\theta^i_i\|\sum_{j\ne i}\|\theta^j_i\| \notag \\
&\quad+ \sum_i \lambda_{\max}(Q_i)\,\|\theta^i_i\|\sum_{j\ne i}\ell_{ij}\,\|\theta^i_j\| \notag \\
&\quad+ \sum_i\sum_{j\ne i}\|\theta^j_i\|\sum_{m\ne i}\ell_{im}\,\|\theta^j_m\| \label{eq:Jtheta}.
\end{align}

Upper-bounding $J_{\eta\theta}$ and $J_{\theta\theta}$ mainly uses the Cauchy-Schwarz (C.S.) inequality. For instance, consider the following term from \eqref{eq:Jetatheta}:
\begin{align*}
 &\sum_i\lambda_{\max}(Q_i)\,\|\theta^i_i\|\sum_{j\ne i}\ell_{ij}\,\|\eta_j\| \\
 & \xrightarrow{C.S} \leq \sum_i\lambda_{\max}(Q_i) \|\theta^i_i\| \Big(\sum_{j\ne i}\ell_{ij}^2\Big)^{1/2}\|\eta\|, \notag \\
 &  \xrightarrow{C.S} \le \Big(\sum_i\lambda_{\max}(Q_i)^2\sum_{j\ne i}\ell_{ij}^2\Big)^{1/2}\|\eta\|\,\|\theta\| .
 \end{align*}
Other terms in \eqref{eq:Jetatheta} and \eqref{eq:Jtheta} involving $\ell_{ij}$ and $\ell_{im}$ are upper-bounded using similar steps. Additionally, consider the term below from \eqref{eq:Jetatheta}:
{\small
\begin{align}
&\sum_i\ell_{ii}\,\|\eta_i\|\Big[\sum_{j\ne i}\|\theta^j_i\| + (N-1)\,\|\theta^i_i\|\Big] \le \notag\\
&\xrightarrow{C.S} \leq \sqrt{N(N-1)}  \sum_i\ell_{ii}\,\|\eta_i\| \Big(\sum_{j=1}^N\|\theta^j_i\|^2\Big)^{1/2},\notag \\
& \xrightarrow{C.S}  \le \sqrt{N(N-1)}\,\max_i\ell_{ii}\;\|\eta\|\,\|\theta\|.
\end{align}
}

The rest of the terms in \eqref{eq:Jtheta} involving $\ell_{ii}$ are upper-bounded using similar steps. This results in the final upper-bound on $J(x,\eta, \theta)$:
$$J \le J_{\eta\eta} + N\sum_i\ell_{ii}\,\|\theta^i_i\|^2 + d_{\eta\theta}\,\|\eta\|\,\|\theta\| + d_{\theta\theta}\,\|\theta\|^2 ,$$
where
{\small
\begin{align*}
d_{\eta\theta} &= \big(N+\sqrt{N(N-1)}\big)\max_i \ell_{ii}+ \Big(\sum_i \lambda_{\max}(Q_i)^2\sum_{j\ne i}\ell_{ij}^2\Big)^{1/2}\\
& \quad+ \max_i\Big(\lambda_{\max}(Q_i)\Big(\sum_{j\ne i}\ell_{ij}^2\Big)^{1/2}\Big)\\
&\quad+ 2\sqrt{N-1}\,\Big(\sum_i\sum_{j\ne i}\ell_{ij}^2\Big)^{1/2},\\[4pt]
d_{\theta\theta} &= \max_i\Big(\lambda_{\max}(Q_i)\Big(\sum_{j\ne i}\ell_{ij}^2\Big)^{1/2}\Big)+ \sqrt N\,\max_i \ell_{ii} \\
& \quad+\Big(\sum_i\sum_{j\ne i}\ell_{ij}^2\Big)^{1/2}. 
\end{align*}
}
\normalsize

\end{document}